# Consistency-Enabled Processes: Developing an Agile Process Kit based on a new Process Paradigm

Thomas Alexander Voelk[a,*], Frederik Beck[a], Thomas Graf[a], Stefan Eric Schwarz[a], Minh Son Lickefett[a], Razieh Dehghani[b], Tobias Düser[a], Anne Koziolek[b], Albert Albers[a]

*[a]IPEK – Institute of Product Engineering, Karlsruhe Institute of Technology (KIT), Kaiserstr. 10, Karlsruhe 76131, Germany*
*[b] KASTEL - Institute of Information Security and Dependability, Karlsruhe Institute of Technology (KIT), Am Fasanengarten 5, 76131 Karlsruhe, Germany*

## Abstract

In interdisciplinary development of cyber-physical systems (CPS), inconsistencies frequently emerge between engineering domains and are often detected only during reviews, causing rising costs and reducing organizational agility. Existing development processes primarily focus on activities and milestones, while consistency is treated as a verification outcome rather than a process-driving element. This paper introduces a consistency-enabled process paradigm that shifts process design from phase-centric planning towards the continuous management of consistency states. Based on a synthesis of consistency management research, established engineering process models, and observations from a highly iterative development environment, key process elements relevant to consistency preservation are identified and transformed into an agile process kit. The proposed approach structures development around consistency state increments, cross-domain consistency coordination, and tool-supported consistency operations, including consistency pushes, alerts, and targeted consistency meetings. The results indicate that consistency can be managed as a continuous property of interdisciplinary engineering activities, enabling earlier identification of inconsistency situations and reducing the need for extensive synchronization efforts. The presented process kit provides a conceptual foundation for designing agile consistency-enabled development processes and contributes towards scalable consistency management in future CPS engineering environments.

## 1. Introduction

Meetings are a core management tool regarding the investigation of a system's feasibility, especially before critical project milestones. Engineering departments around the world facilitate them, but seemingly, nobody truly enjoys them: such meetings involving an overall engineering environment tend to include too many people and suffer from low demonstrability – resulting in decreasing overall group performance [1]. In agile development in large-scale environments, such unregulated meetings are reported as one of the major challenges in current engineering practice [2, 3].

Yet, such meetings remain necessary as they are the way the system is developed. Especially for “advanced systems” that result from further integration of mechatronic systems through cyber-physical to interconnected and smart products [4], the limitations of those approaches become more and more visible: The interconnected, emergent, and interdisciplinary nature of the system behavior and architecture makes clear decision-making difficult or even impossible, leading to inconsistent decision-making foundations. By remaining in the old logic of big engineering reviews, organizations miss relevant difficulties in their systems design – or lose their agility (as an attribute describing the ability to react to changes regarding the process plan [5, 6]) in reacting to problems in a quick and efficient manner.

A key to this issue is consistency: Consistency describes a state without contradictions [7, 8] (and therefore the target state of any development project). Consistency is directly linked to the agility of an engineering organization [9]. While the effect is clearly described, its rooting in engineering practice as well as its consequences on process design remain insufficiently discussed [10].

With the introduction of consistency preservation tooling not only for cyber-physical systems (CPS) [11], a change in the current consistency management practice can be emphasized. This work seeks to investigate where exactly such tooling can leverage current development process logic, what process elements are needed to achieve agility, and how they can be configured to realize an agile consistency-enabled process kit.

# 2. Related work

Inconsistency is a term mostly defined from formal mathematics and informatics viewpoints. It describes a state where two statements on a model or a set of models can’t be fulfilled at the same time [7]. Therefore, consistency describes the opposing state, where the system can be built without contradiction. While this understanding is completely logical, it is often difficult to map this understanding onto actual engineering practice [10]. In contrast to traceability, consistency means that different models that represent the same system of interest and are modelled from different domain views do not contradict each other [12].

The handling of consistency becomes difficult in complex development environments, which can result from the tendency towards more connected systems [4] but also from simultaneous cross-generational considerations of parallel development projects. To describe such cross-generational development, the model of SGE – System Generation Engineering can be applied [13]: Each new system generation can be understood as the transformation of a reference system by applying one of three variation operators. To incrementally develop each generation, engineering generations describe different states within the development of a generation.

The amount of change, the knowledge about reference system elements, as well as the resulting complexity of a system are central dimensions for evaluating a variation's impact on consistency [14].

Established consistency management approaches require a rather holistic understanding of the occurrence of inconsistency in a process to effectively manage it [15]. This required level of detail is currently limiting the applicability in agile contexts [16], and is not clear enough for CPS [8, 17].

To highlight the occurrence of inconsistency in the development of such engineering generations, both its detection and emergence can be investigated using the Advanced System Triple (AST) Approach [18]: The AST approach introduces a fine-grained micro-process model designed to display the interplay of a system of objectives and a system of objects connected and transformed by an operation system through analysis and synthesis activities [19].

This model emphasizes human aspects of individual thinking, acting, and interactions between individuals based on documented objects, as well as process aspects of co-evolution and iteration in engineering. Also, it is the foundation for further process (meta-)models such as the integrated product engineering meta-model (iPeM) [20].

Previous work [21] identified that in engineering processes, 75% of the identified inconsistencies in engineering environments can only be detected in the system of objects (and therefore after implementation), while the majority of inconsistency situations result from the operation system (and therefore before implementation happens). This indicates that effective consistency management has to be built around both the activity of inconsistency detection at its core in human behavior and the localization of inconsistency in the iteration process as soon as possible. In current engineering process models, the detection of inconsistencies is either discussed implicitly (e.g., in VDI 2221, or in current agile approaches [22, 23]), or explicitly but vaguely (e.g., in VDI 2206, or ISO 15288 [24, 25]). Localizing and resolving inconsistency is mostly discussed within tool-based design support research [11, 26].

# 3. Research Design

The aim of this work is to present a proposal for an agile process kit from a new process description paradigm based on consistency-oriented process descriptions. To achieve this, we want to answer the following research questions (RQs):

- What process elements are currently used to preserve consistency in current-state engineering processes?
- How does the shift from activity-based to consistency-state-based process paradigms affect process elements and orchestration?
- What process elements result for an agile process kit oriented on the new consistency-enabled process paradigm?

We want to answer the given RQs by applying the design research method introduced by Marxen and Albers [27]. Its core idea is to investigate best practices and current problems in engineering design as a basis for iterative support design, and incrementally validate the resulting design.

Starting with the investigation of current challenges and best practices from literature and practice, Section 4 establishes reference process elements at different levels of detail in the process and compares the analysis with engineering practice. The findings are compared to a case study from iterative development processes and agile practices on a student race car team scientifically investigated as part of the research platform of the collaborative research center (CRC) 1608 – Convide. There, the development process of three simultaneously developed vehicles is investigated using the reference process elements, providing evidence for the resulting answer to RQ1.

Based on the identified elements of consistency-enabled best practice, minimum viable consistency-enabled process elements are systematically deducted in section 5, proposing a new paradigm of process development. Based on this elemental process configuration, an orchestration logic is defined. Both aspects in combination answer RQ2.

As not only the orchestration logic, but also the domain-specific synthesis- and analysis cycles have to be discussed to enable incorporation, section 6 investigates how such activities are performed from a single domain's view, answering RQ3.

# 4. Assessing the role of consistency-related process elements

## 4.1. Consistency preservation in generic reference process elements based on Wilmsen et al.

As discussed in section 2.2, current process models are either modeled from a phase-centered or development-activity-centered process paradigm. To construct a paradigm shifted towards consistency-enabled processes, typical elements for processes have to be identified to enable transfer of consistency management-related practices into concrete process models. To enable this, a meta-level understanding of processes is necessary. In this context, Wilmsen [28] presents a reference process kit based on the integrated product engineering meta-model (iPeM) [20], containing configurable process elements that can be individually combined to create demand-tailored processes.

To narrow down the relevant elements, a first core assumption is made: As indicated by Voelk et al. [21] in previous work, inconsistency is mostly discovered in the system of objects, where tangible development increments are available. This is also the only state in which tool-based consistency management can effectively operate. Therefore, consistency-enabled processes must be centered around analyzable states of the system of objects.

The only two types of process elements in the reference process kit of Wilmsen [28] to which this applies are goals, reviews/milestones, and deliverables. They are directly linked to corresponding activity-based process elements.

Goals are the most abstract reference process element and represent the desired target state of the system under development. As part of the system of objectives, goals describe the intended condition of the system at the end of the project or at a defined point in time during the project, resulting in engineering requirements by appointing designated requirement values. Since engineering projects are characterized by continuous learning and refinement, these goals may evolve throughout the development process. Goals are therefore necessary as a reference for validation and decision-making. Yet, for consistency-enabled processes, they remain too abstract, as they typically do not describe a concrete engineering state, but rather the direction towards which development activities are oriented.

Reviews and milestones, in contrast, are synchronization points within a project that support decision-making regarding future development activities. They provide opportunities to assess a defined system state against previously agreed objectives and deliverables. In practice, the required goals and deliverables for each milestone are jointly defined by the development team. Examples include management reviews, project presentations to steering committees, or sprint reviews in agile development approaches. Because reviews are directly linked to a specific system state that can be assessed and discussed, inconsistencies are often identified during these events.

Lastly, deliverables are tangible objects or artifacts that can be derived from project goals and are expected to be available at a defined point in time, such as a milestone or review. They represent the most concrete reference process element and provide an explicit representation of the current state of the system of objects (including not only design artifacts, but also simulations or validation systems). As the artifacts that are assessed during review events, deliverables constitute the primary basis for detecting, analyzing, and discussing consistency and inconsistency within engineering processes.

## 4.2. Process elements for consistency preservation in Formula Student

In addition to the generic process model investigation, the development practice in an agile and dynamic Formula Student Team as part of the research platform of the CRC Convide was compared to the findings: In a retrospective case study, the development process of the three vehicle types (hydrogen combustion, BEV, BEV autonomous) developed for the 2026 season was investigated. By using the reference process elements of Wilmsen [28], the season's development process was reconstructed by comparing the documented process steps as well as situation-specific problem-solving steps with the reference process elements.

As only around 9 months are available to develop the next generation of vehicles, and the domain-specific teams are mostly independent in their respective practices and processes, only the most necessary process elements for coordination are used. In such an ad hoc environment, only goals, milestones, phases, and deliverables are defined: the milestones are defined as events connected to explicit goals at the end of different phases that have to be achieved, and result in “freezes” effectively locking in concepts, designs, and manufacturing. Yet, the Formula Student teams also define critical deliverables as synchronization points between different development domains where, from experience of previous years, critical points of failure were already observed. Most of those critical points are critical inconsistency situations, ultimately delaying delivery of the developed car, or even resulting in fatal errors in competition.

# 5. Proposing the consistency-enabled process paradigm

In Section 4, the current best practices are investigated based on established theoretical work, as well as the implications of process realization in an exemplary agile and highly iterative development organization. Yet, those considerations were only able to highlight consistency practices in already established processes. Based on the insights found, we present the necessary modeling elements to introduce consistency-enabled processes as a proposed new engineering process paradigm.

We base this process paradigm around the learnings from the previous section, summarized in the following core assumptions:

1. Consistency-enabled processes are modeled around succeeding consistency states of the system of objects in a single domain during concurrent design.
2. Consistency-enabled processes are based on continuous exchange of information between engineering domains on the current consistency state.
3. Consistency-enabled processes are not independent of reviews and milestones but reduce the necessary communication effort to facilitate them.

Based on those assumptions, the following subsections propose the paradigm logic of consistency-enabled processes around two core perspectives: The perspective of the elementary process from a single domain point-of-view, and the coordination perspective from a cross-project collaboration level.

## 5.1. The elementary consistency-enabled process: the consistency state increment

Based on core assumption 1, the elementary consistency-enabled process must be oriented on the incremental step of development between two inspectable states of the system of objects (including all design models as well as simulations, documentations, etc.), which we define as a **consistency state increment**. Based on the idea of the AST approach, this incremental step consists of the analysis and synthesis steps inside a single domain. We postulate that between two investigable consistency states (meaning two succeeding states of the system of objects that include investigable consistency relations between development artifacts), no (tool-based) consistency analysis can be performed effectively, as consistency considerations between those steps would drastically slow down the development process.

## 5.2. Coordination of consistency-enabled process across domains

With the explicit modelling of consistency states of a single increment, the coordination of those consistency states across domains becomes possible, resulting in the consideration of core assumptions 2 and 3.

For a single domain, a process modelling with consistency-state increments would result in a sequence of individual process steps. In the notion of the model of SGE, this would result in a set of domain-specific engineering generations. We propose the following extended notion, with $d$ as the indicator of the domain, where $i$ as the index of the corresponding system generation, and $j$ as the index of the increment are already established [13]:

$$E_{i,j}^{d} \tag{1}$$

The notion for the third engineering generation for the second system generation in a hydraulic brake system would therefore result in the following notion:

$$E_{i=2,j=3}^{d=hydraulic\ brake} \tag{2}$$

This way, each domain is able to clearly identify the resulting development generations (and therefore consistency states). Still, on a cross-project scale, those increments are not coordinated. To enable interoperability with the current notion of the model of SGE, we consider each domain-specific engineering generation as an engineering generation of the corresponding system generation. This way, a clear mapping is possible: Each engineering generation of a single domain is an engineering generation of the system generation, but not each resulting engineering generation of the system generation is directly linked to the domain-specific engineering generation.

Especially in interdisciplinary collaboration, the individual domain development cycles are heterogeneous, resulting in irregular deployment of new development generations (e.g. software being easier adapted as mechanical hardware). This results in the necessity of a cross-generational management layer that exceeds domain-specific expertise: A coordination entity is required that continuously deploys changes to the overall engineering generation (and therefore also consistency information) to all affected domains.

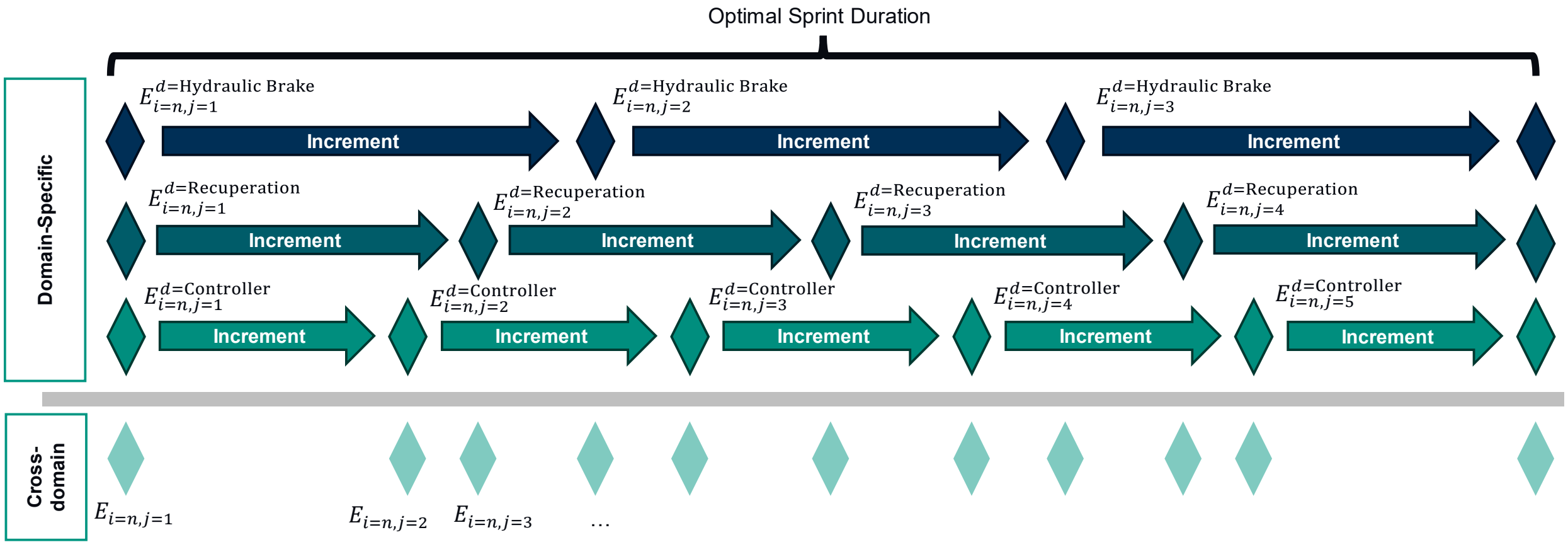

Fig. 1: Cross-domain coordination of consistency-enabled processes on the example of different domains in an HEV brake system design process

Also, synchronization points (i.e., as milestones) could be required to still allow for management intervention and alignment of the shared system of objectives, which should be organized by shared milestones or synchronization points, where two or more domains deploy their increments in parallel. The time between two synchronization points should be adapted situation- and demand-oriented, and result in an optimal sprint interval.

By combining single-domain considerations of consistency state increments with their identifiable domain-specific development generations, cross-domain coordination layers integrating and managing the overall consistency state of the resulting system generation, and coordination points to enable overarching discussion based on the transparent state of consistency, the process paradigm of consistency-enabled processes results in structured processes as shown in Fig. 2.

# 6. A domain-specific agile process kit for consistency-enabled processes

## 6.1. Defining the basic operations of agile process kits for consistency-enabled processes

Implementing scaled processes based on the paradigm of consistency-enabled processes requires tool-based support: When new development generations are continuously deployed, consistency checking is only feasible when the required consistency information (or information on changes to inconsistent engineering states) is made transparent. While manageable for small systems and development organizations, especially for complex systems, those communication tasks are only feasible on an industrial scale if they are automatable. Yet, also automatable approaches need development processes targeted to be scalable across large development environments.

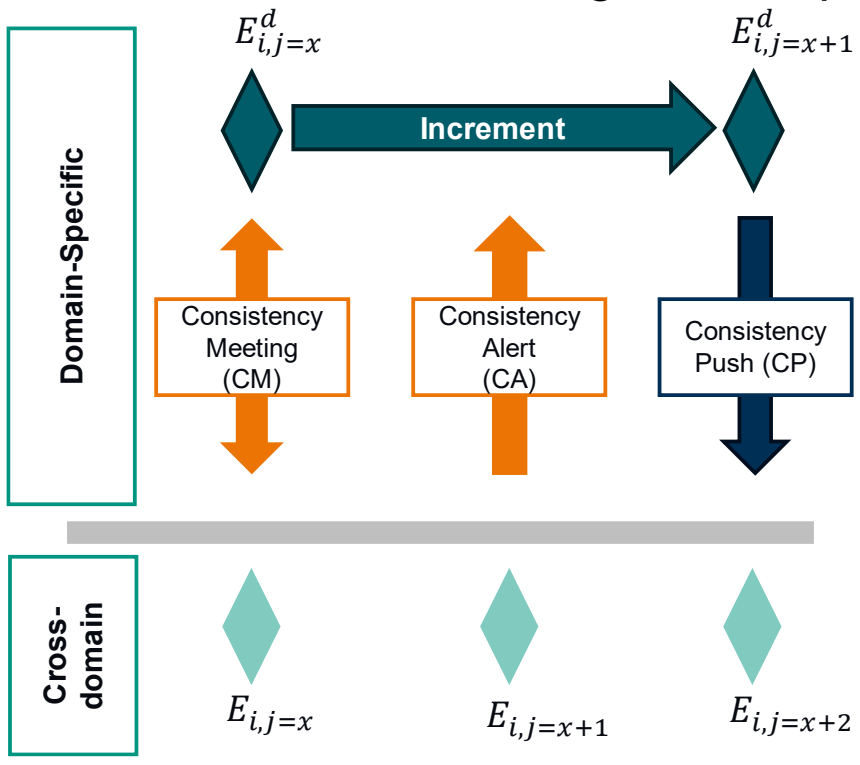

Fig. 2. The activities of a consistency-enabled agile process kit

Especially here, process design needs to consider what activities engineers will perform in their domain-specific engineering (as seen with the introduction of PDM/PLM systems fundamentally changing design workflows). Based on the proposed process paradigm, we propose three main activities in consistency-enabled processes between domain-specific practice and cross-domain collaboration that are given in Fig. 2 and further explained in the following subsections.

## 6.2. Consistency Meetings as a useful remaining artifact from manual consistency management

Typically, (in-)consistency remains somewhat ambiguous to engineers during their development, and does not only result from differing implementations, but also from misunderstandings, different competencies, different epistemic backgrounds, or simply because of a lack of communication [29]. All those aspects are relevant for resolving unclear situations. Although cross-domain consistency management tools can help with this by resolving unambiguous cases, there might still be decision-making conflicts or trade-off decisions that require manual intervention. Therefore, consistency meetings remain a useful operation for consistency management. The core change to established practice is that now consistency meetings are only conducted when necessary (e.g., when a critical consistency alert from deployment from another domain is too close to the own consistency push, so joint decision-making on the correct conflict resolution is needed).

## 6.3. Consistency Pushs

Every time a consistency state increment is finished, the domain-specific development result (displayed as a model or a set of models) is propagated to a cross-domain consistency management tool. Such a tool therefore has to compile a consistent system state based on the introduced engineering change (or “Delta”). Consistency pushes can also include design space exploration: if a premature incremental change is considered, it can be pushed to the cross-domain level management tool but not deployed. This way, the possible impact of a design increment can be investigated before creating unwanted impact.

## 6.4. Consistency Alerts and reactions to them

When other domains deploy a Delta to the cross-domain consistency management tool, new consistency information is available: For each domain simultaneously developing, the old consistency state used for their increment becomes outdated. Therefore, the consistency alert informs about the corresponding changes and triggers a Delta-Analysis: If the new consistency state is uncritical (e.g., because the relevant models for a development domain did not change at all), no further action is required. If the Delta-Analysis results in a clear inconsistency between the newly deployed engineering generation and the engineering generation the current development increment was based on, immediate action has to be taken. Depending on the severity of the change, such action includes an unplanned emergency increment, further discussion with affected developing domains, or even the cancellation of an increment, as the development result might not be achievable because the premises of the increment were false.

# 7. Conclusion and Outlook

This paper introduced a consistency-enabled process paradigm that shifts engineering process design from activity-centric planning towards the management of consistency states. Based on established process models, consistency management research, and observations from highly iterative CPS development, a set of core process elements was synthesized into an agile process kit. The results suggest that consistency should be treated as a continuously managed property of development rather than merely an outcome of review activities. By linking inconsistency symptoms in engineering artifacts to their underlying causes, the proposed paradigm enables more targeted interventions and supports agility in interdisciplinary CPS development. The proposed process elements are intentionally generic and therefore require adaptation to specific organizational contexts. Furthermore, the process kit has so far been derived from conceptual synthesis and observations in a Formula Student environment and has not yet been validated in industrial practice. To fully conclude the feasibility of the derived process kit, explorative research and implementation studies have to be conducted. Consequently, future work will focus on transferring the approach to established process models and evaluating it through experimental studies and CPS demonstrators. Additional research is needed on consistency metrics, tool-supported consistency preservation and traceability, as well as the scaling of consistency management across system generations, production and validation systems, and ultimately across organizational boundaries within distributed value networks.

**Acknowledgements**

This work was funded by the Deutsche Forschungsgemeinschaft (DFG, German Research Foundation) – SFB 1608 – 501798263.